\documentclass[conference]{IEEEtran}

\usepackage{cite}
\usepackage{amsmath,amssymb}
\usepackage{graphicx}
\usepackage{booktabs}
\usepackage{tabularx}
\usepackage{array}
\usepackage{colortbl}
\usepackage{xcolor}
\usepackage{listings}
\usepackage{upquote}
\usepackage{placeins}
\usepackage{microtype}
\let\labelindent\relax
\usepackage{enumitem}
\usepackage{flushend}
\usepackage{url}
\usepackage[hidelinks]{hyperref}

\definecolor{ieeeBlueTint}{RGB}{232,240,254}
\definecolor{stallBg}{RGB}{252,232,230}
\definecolor{stallRed}{RGB}{165,14,14}
\definecolor{codeBg}{RGB}{248,249,250}
\definecolor{codeBorder}{RGB}{218,220,224}
\definecolor{codeComment}{RGB}{71,85,105}
\definecolor{codeKeyword}{RGB}{29,78,216}

\newcommand{\sig}[1]{\texttt{\small #1}}

\lstdefinelanguage{SystemVerilog}{
  morekeywords={localparam,int,wire,signed,assert,property,posedge,disable,iff},
  sensitive=true,
  morecomment=[l]{//},
  morecomment=[s]{/*}{*/},
}
\setlist[itemize]{leftmargin=1.3em, itemsep=2.5pt, topsep=3pt, parsep=0pt}
\setlist[enumerate]{leftmargin=1.4em, itemsep=2.5pt, topsep=3pt, parsep=0pt}

\begin{document}

\title{Credit-Based vs.\ Windowed Bulk-Commit\\Flow Control: A Hardware Microarchitecture\\and Buffer-Sizing Guide}

\author{
  \IEEEauthorblockN{Suraj Rao}
  \IEEEauthorblockA{TPU Design Engineer, Google\\
  Mountain View, CA, USA}
}

\maketitle

\begin{abstract}
Digital design and Design Verification (DV) engineers routinely build high-throughput on-chip links using two established bounded-buffer approaches: fine-grained Credit-Based Flow Control (CBFC) and what we refer to here as Windowed Bulk-Commit Flow Control (coarse-grained tile credits paired with a random-offset circular receiver SRAM). Although both protocols prevent buffer overflow across retimed producer-consumer interfaces, textbooks and interview guides almost always teach CBFC in isolation and rarely compare it directly against Windowed Bulk-Commit Flow Control. Written for students, interns, new college graduates, interview-prep readers, and practicing RTL/DV engineers, this guide walks through both established protocols from first principles---using cycle-by-cycle timing traces, concrete pointer walkthroughs, a tile-conservation buffer-sizing model, an architectural comparison matrix, and wrap-safe SystemVerilog Assertions (SVA).
\end{abstract}


% ============================================================================
\section{Why Compare These Two Protocols?}
% ============================================================================

Every hardware engineer learns FIFO-based Credit-Based Flow Control (CBFC) early in their career: a sender tracks free receiver slots in a credit counter, a receiver buffers data payloads in an input FIFO, and each popped data payload returns one credit. CBFC is the workhorse behind Networks-on-Chip (NoCs), die-to-die interconnects, and ordered point-to-point links~\cite{dally2004}.

In modern accelerators and memory subsystems, however, senders frequently fetch data from off-chip HBM or DDR whose responses return out of order with variable latency, while downstream compute engines need random access and multi-pass data reuse. Traditional FIFO-based CBFC struggles here because a strict FIFO forces expensive sender-side reorder buffers (ROBs) and receiver-side destructive reads (these limits come from the FIFO structure rather than credit allocation itself). To solve this, hardware architects pair coarse-grained tile credits with an addressable circular SRAM---a widely used industrial pattern we refer to as Windowed Bulk-Commit Flow Control---writing arriving data payloads directly into receiver SRAM out of order and committing completed batches together.

Rather than proposing a novel protocol, this guide provides a clear, self-contained microarchitectural comparison of both production-proven designs. It focuses on analytical modeling, cycle-level intuition, and DV sign-off pitfalls; cycle-accurate simulation benchmarks are left as future work. Table~\ref{tab:nomenclature} summarizes the key notation and hardware parameters used throughout both protocols.

\begin{table*}[!t]
\centering
\caption{Nomenclature---Key Parameters \& Signals (CBFC vs.\ Windowed Bulk-Commit Flow Control)}
\label{tab:nomenclature}
\renewcommand{\arraystretch}{1.08}
\footnotesize
\begin{tabularx}{\textwidth}{@{}l X@{}}
\toprule
\textbf{Symbol} & \textbf{Meaning \& Hardware Role} \\
\midrule
\rowcolor{ieeeBlueTint}\multicolumn{2}{@{}l}{\textbf{Credit-Based Flow Control (CBFC)}} \\
\midrule
$C$ & Initial sender credit budget ($C \le \mathrm{FIFO\_Depth}$); maximum data payloads allowed in flight. \\
$B$ ($B_{\mathrm{link}}$) & Peak link bandwidth in data payloads per cycle (baseline $B = 1$). \\
$\mathrm{LS}, \mathrm{LSR}, \mathrm{LR}, \mathrm{LRS}$ & Loop latency stages: Sender turnaround ($\mathrm{LS}$), forward retimers ($\mathrm{LSR}$), Receiver turnaround ($\mathrm{LR}$), and return retimers ($\mathrm{LRS}$). \\
$L$ & Total per-payload credit round-trip latency: $L = \mathrm{LS} + \mathrm{LSR} + \mathrm{LR} + \mathrm{LRS}$ (cycles). \\
$M$ & Coarse credit granularity ($1\text{ credit} = M\text{ payloads}$; default $M = 1$). \\
$D_{\mathrm{CBFC\_min}}$ & Minimum receiver FIFO depth for lossless streaming: $\lceil L \cdot B_{\mathrm{link}} \rceil$. \\
\midrule
\rowcolor{ieeeBlueTint}\multicolumn{2}{@{}l}{\textbf{Windowed Bulk-Commit Flow Control}} \\
\midrule
$N$ & Physical receiver SRAM depth (\sig{SRAM\_NUM\_ENTRIES}; any generic depth, e.g., 48 or 64). \\
$N_{\mathrm{tile}}$ & Tile size: minimum block of data payloads forming one compute and reclaim unit (Receiver frees $N_{\mathrm{tile}}$ slots and pulses \sig{Tile Done} when done). \\
$K_{\mathrm{commit}}$ & Sender's bulk-commit batch size (\sig{Number of Credits} pulsed with \sig{Credit Update Enable}; can be a sub-tile $\le N_{\mathrm{tile}}$). \\
$\mathrm{AWP}, \mathrm{CWP}$ & Write pointers: Active Write Pointer ($\mathrm{AWP} = (\mathrm{CWP} + \text{Write Address Offset}) \bmod N$, indexes SRAM write port) and Credit Write Pointer ($\mathrm{CWP}$, committed frontier). \\
$\mathrm{ARP}, \mathrm{CRP}$ & Read pointers: Active Read Pointer ($\mathrm{ARP} = (\mathrm{CRP} + \text{Read Address Offset}) \bmod N$, indexes SRAM read port) and Credit Read Pointer ($\mathrm{CRP}$, reclaim frontier). \\
$T_{\mathrm{comp}}$ & Compute duration (cycles) Receiver needs to process one tile of $N_{\mathrm{tile}}$ entries (including multi-pass reuse). \\
$B_{\mathrm{eff}}$ & Idealized effective compute consumption rate: $\min(B_{\mathrm{link}},\, N_{\mathrm{tile}} / T_{\mathrm{comp}})$ (payloads/cycle). \\
$L_{\mathrm{tile}}$ & Coarse \sig{Tile Done} round-trip flight time from Receiver pulsing \sig{Tile Done} until the first newly unlocked payload arrives at Receiver. \\
$\Delta_{\mathrm{skew}}$ & Additional refill delay (cycles) caused by the single longest out-of-order HBM straggler in a tile batch (e.g., 8 cycles). \\
$T_{\mathrm{refill}}$ & Full tile refill time (cycles): $L_{\mathrm{tile}} + N_{\mathrm{tile}} / B_{\mathrm{link}} + \Delta_{\mathrm{skew}}$. \\
$W_{\min}$ & Minimum SRAM tiles to keep compute fed: $1 + \lceil T_{\mathrm{refill}} / T_{\mathrm{comp}} \rceil$. \\
$D_{\mathrm{win\_min}}$ & Minimum receiver SRAM depth in entries: $N_{\mathrm{tile}} \cdot W_{\min}$. \\
\bottomrule
\end{tabularx}
\end{table*}

% ============================================================================
\section{Credit-Based Flow Control (CBFC)}
% ============================================================================

\subsection{Interface, Latency Model \& Lossless Bounds}

\begin{figure*}[!t]
  \centering
  \includegraphics[width=0.80\textwidth]{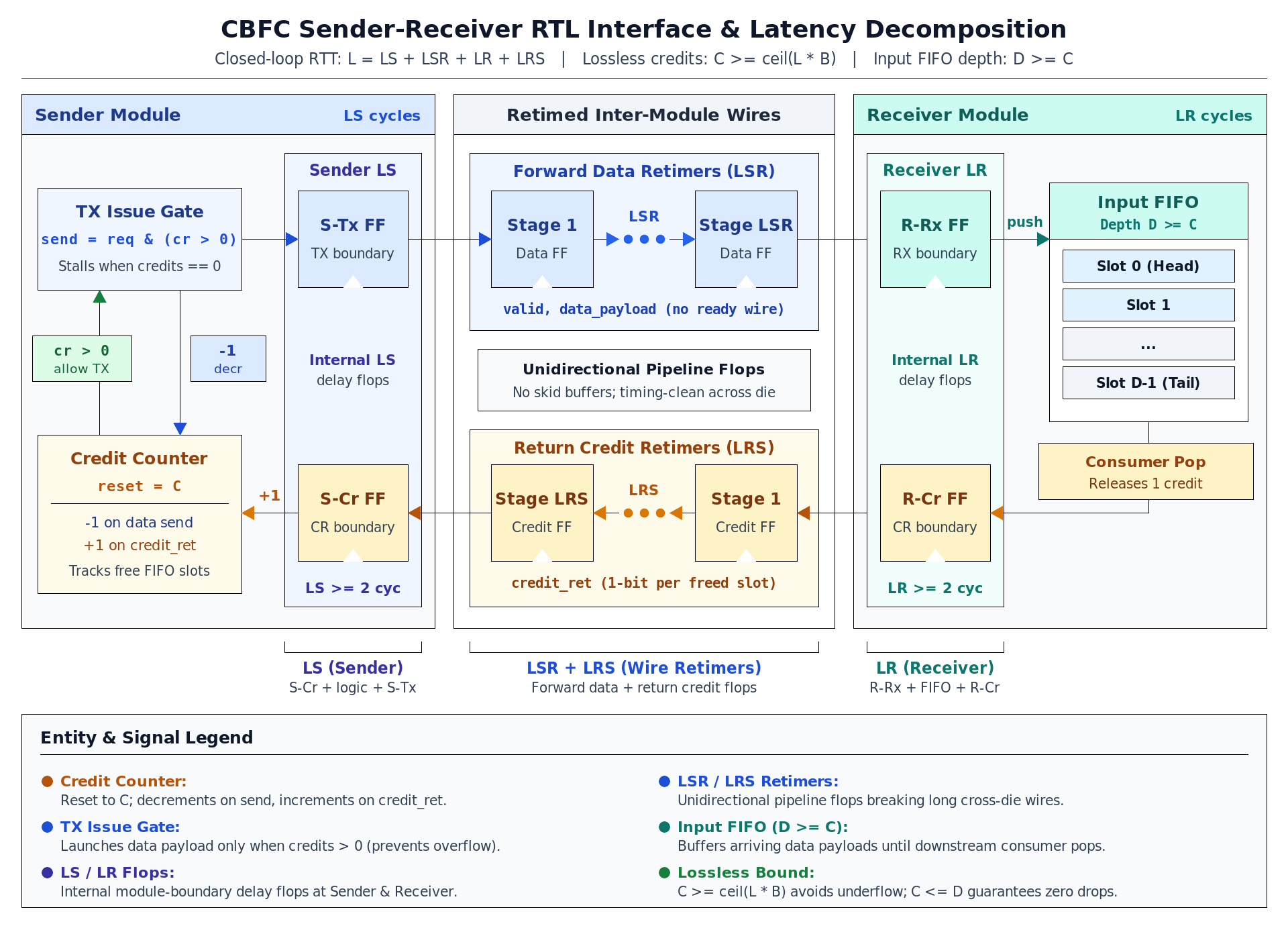}
  \caption{Traditional CBFC Sender--Receiver RTL Interface \& Latency Decomposition (Credit Counter, TX Issue Gate, Input FIFO, LSR/LRS Retimer Flops, and LS/LR Internal Flops).}
  \label{fig:cbfc_arch}
\end{figure*}

Consider a point-to-point link between Sender and Receiver sharing the same clock, reset, and power domain. Sender maintains a decrementing credit counter initialized to $C$ on reset, while Receiver maintains an input FIFO of depth at least $C$ (Fig.~\ref{fig:cbfc_arch}).

\begin{figure*}[!t]
  \centering
  \includegraphics[width=0.86\textwidth]{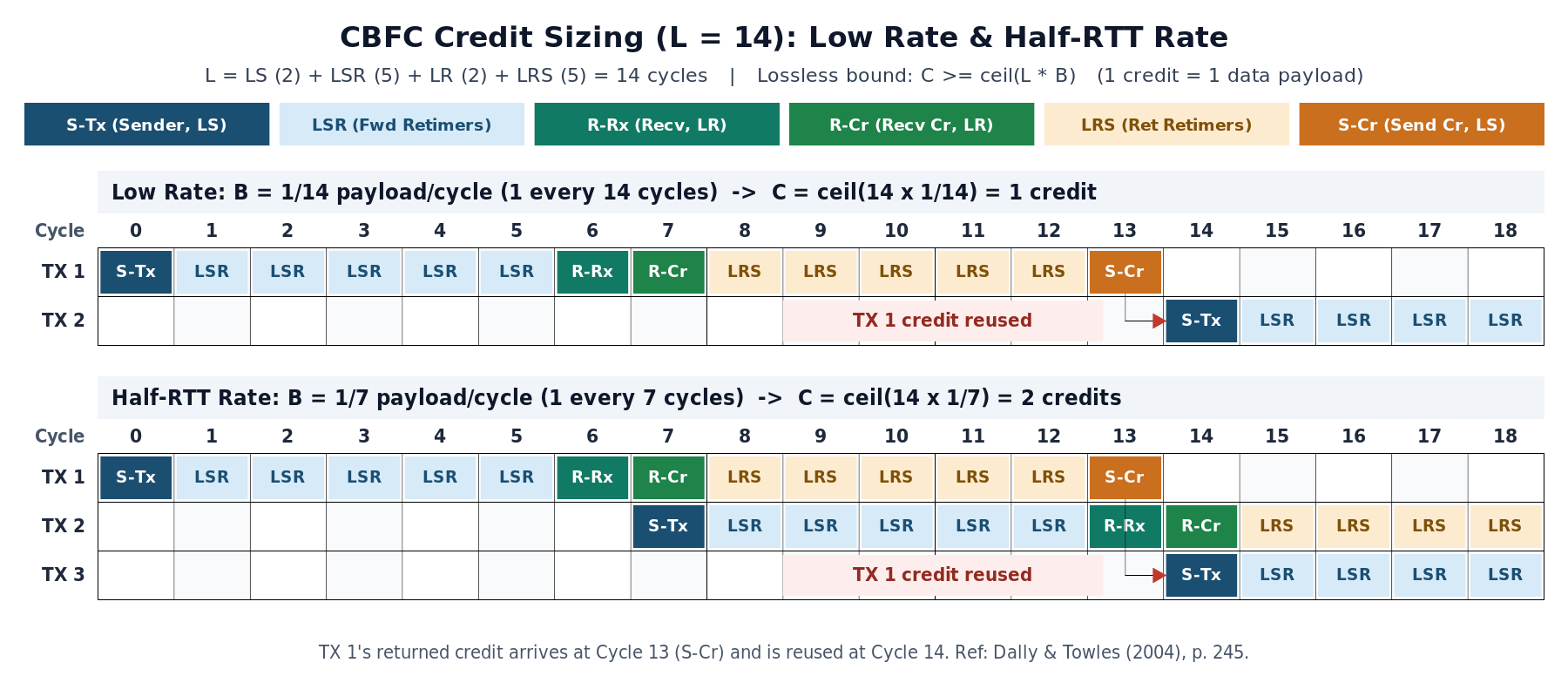}
  \caption{CBFC Pipeline Timing (Part 1) for Low Rate ($B = 1/14$ payload/cycle, $C = 1$) and Half-RTT Rate ($B = 1/7$ payload/cycle, $C = 2$) over $L = 14$ cycles (adapted from Dally \& Towles~\cite{dally2004}, p.~245).}
  \label{fig:cbfc_timing_p1}
\end{figure*}

\begin{figure*}[!t]
  \centering
  \includegraphics[width=0.84\textwidth]{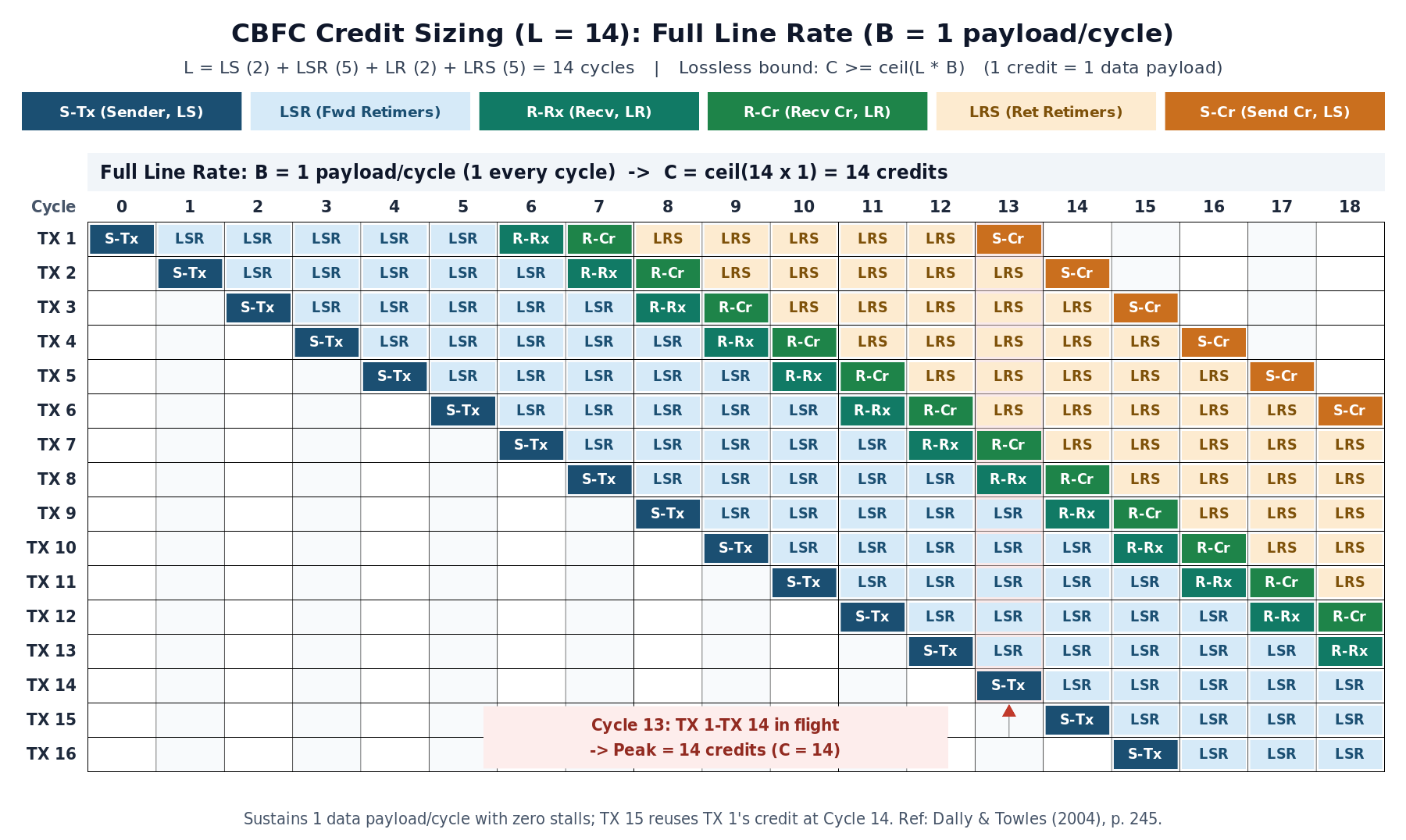}\\[5pt]
  \includegraphics[width=0.84\textwidth]{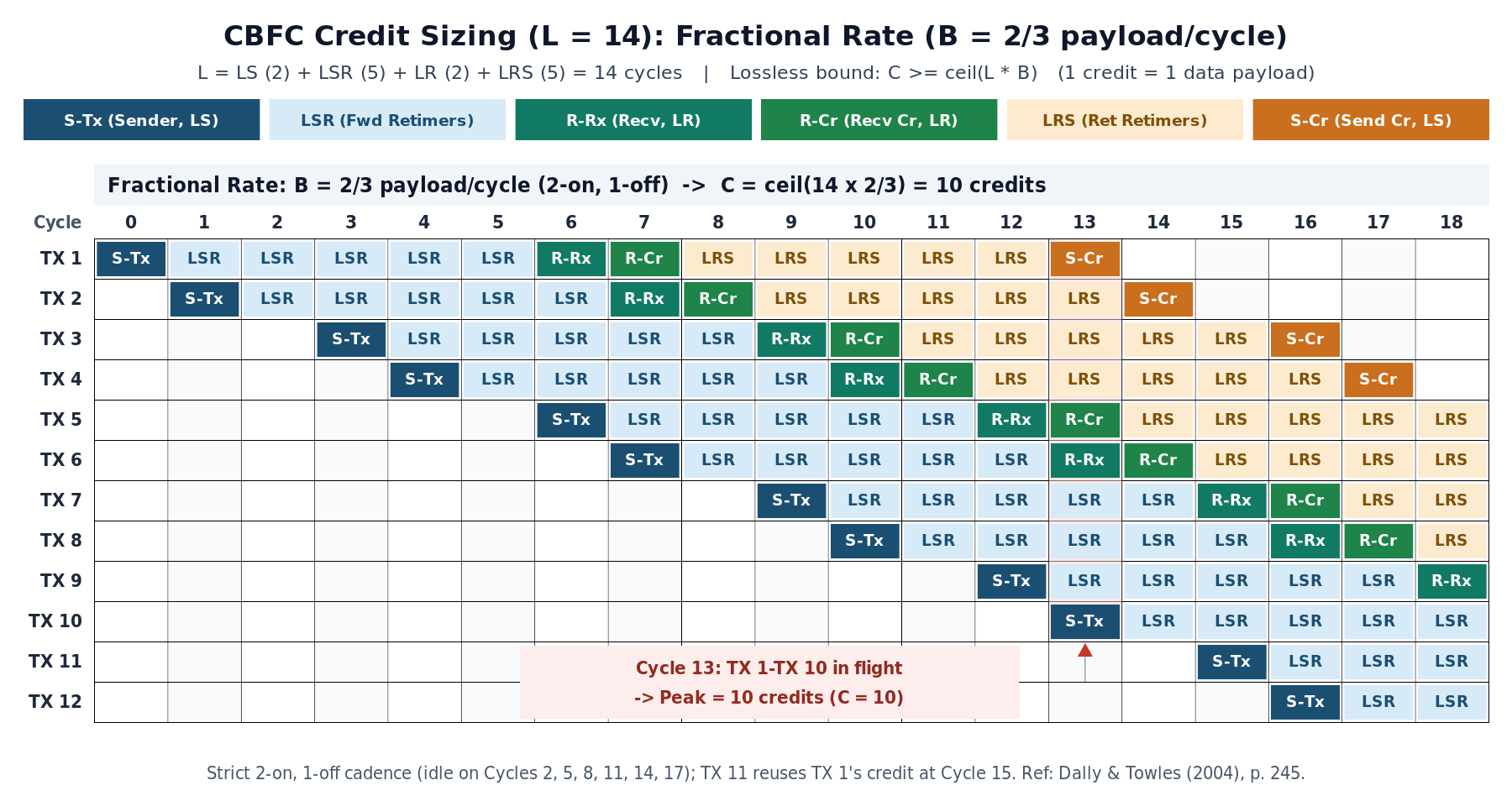}
  \caption{CBFC Pipeline Timing (Parts 2 \& 3) over $L = 14$ cycles. Top: Full Line Rate ($B = 1$ payload/cycle, $C = 14$), showing 14 simultaneous in-flight transactions at Cycle~13. Bottom: Fractional Rate ($B = 2/3$ payload/cycle, strict 2-on, 1-off cadence, $C = 10$), showing 10 simultaneous in-flight transactions at Cycle~13.}
  \label{fig:cbfc_timing_p23}
\end{figure*}

\begin{itemize}
  \item \textbf{Interface Signals:} Forward 1-bit \sig{Valid} and data bus (\sig{DATA\_WIDTH}); backward 1-bit \sig{Credit Return}. In our baseline example, peak bandwidth is $B = 1$ payload/cycle ($1\text{ credit} = 1\text{ data payload}$).
  \item \textbf{Round-Trip Latency ($L$):} Total loop latency equals the sum of four pipeline stages: forward retimer flops ($\mathrm{LSR}$), receiver turnaround from \sig{Valid} arrival to \sig{Credit Return} ($\mathrm{LR}$), return retimer flops ($\mathrm{LRS}$), and sender turnaround from \sig{Credit Return} to the next \sig{Valid} ($\mathrm{LS}$):
  \begin{equation}
    L = \mathrm{LS} + \mathrm{LSR} + \mathrm{LR} + \mathrm{LRS}.
  \end{equation}
  In real ASIC designs, $\mathrm{LR}$ and $\mathrm{LS}$ are typically at least 2 cycles each because module-boundary timing rules register both incoming and outgoing interface signals to help close physical design (PD) timing.
  \item \textbf{Lossless Sizing Bounds \& Fractional Bandwidth:} Sustaining full bandwidth $B$ (payloads/cycle) without idle bubbles (underflow) requires $C \ge \lceil L \cdot B \rceil$ (reducing to $C \ge L$ at $B = 1$), while preventing data payload loss (overflow) requires $C \le \mathrm{FIFO\_Depth}$~\cite{dally2004,kung1994}. For fractional bandwidths---such as sending 2 data payloads every 3 cycles ($B = 2/3$) over an $L = 14$-cycle loop---this yields $C \ge \lceil 14 \cdot 2/3 \rceil = \lceil 9.33 \rceil = 10$ credits (illustrated across four bandwidths in Fig.~\ref{fig:cbfc_timing_p1} and Fig.~\ref{fig:cbfc_timing_p23}, following Dally \& Towles~\cite{dally2004}). Note that $C \ge \lceil L \cdot B \rceil$ assumes evenly paced traffic (such as a smooth \sig{110110...} pattern for $B = 2/3$). If traffic arrives in bursts with the same average bandwidth, credits must cover the busiest $L$-cycle stretch ($C \ge \text{max payloads sent in any } L \text{ consecutive cycles}$). For example, over an $L = 4$-cycle loop at average rate $B = 2/3$, an evenly paced \sig{110110...} pattern sends at most 3 payloads in any 4 consecutive cycles (so $C = 3$ works). By contrast, a bursty \sig{111100111100...} pattern sends 4 payloads back-to-back on cycles 0--3 before the credit from cycle~0 comes back on cycle~4---so $C = 3$ stalls on cycle~3, while $C = 4$ absorbs the entire burst with zero stalls. While our diagrams assume $1\text{ credit} = 1\text{ data payload}$, designs can also use coarse credit granularity ($1\text{ credit} = M\text{ data payloads}$) to cut \sig{Credit Return} event rate by $1/M$. Because Sender must still track payloads sent per credit with an internal $\bmod\text{-}M$ counter and Receiver waits to accumulate $M$ pops before returning a credit, coarse credits do not reduce total receiver FIFO capacity---in fact, the batching delay typically requires up to $M - 1$ extra payload entries to prevent underflow bubbles~\cite{kung1994,kung1995}. For example, at $L = 14$, $B = 1$, and $M = 2$, waiting for Receiver to pop both data payloads before returning a credit extends the effective loop to 15 cycles, requiring $C_{\mathrm{coarse}} = \lceil (14 + 1) / 2 \rceil = 8$ credits (16 receiver FIFO entries instead of 14) to avoid a 1-cycle stall.
  \item \textbf{Reset \& Software Visibility:} Reset-time initialization to $C$ assumes Sender and Receiver exit reset together. When blocks exit reset on different cycles, require software-programmable credit limits, or expose live credit counts for debug, additional RTL synchronization and DV checks are required.
\end{itemize}

\subsection{Cycle-by-Cycle Walkthrough: Why \texorpdfstring{$C \ge L$}{C >= L} Matters}

On every cycle, Sender may transmit whenever its credit counter is non-zero (decrementing on \sig{Valid}, incrementing on \sig{Credit Return}). Receiver pushes each incoming data payload into its FIFO and pulses \sig{Credit Return} whenever an entry is popped.

\begin{figure*}[!t]
  \centering
  \includegraphics[width=0.84\textwidth]{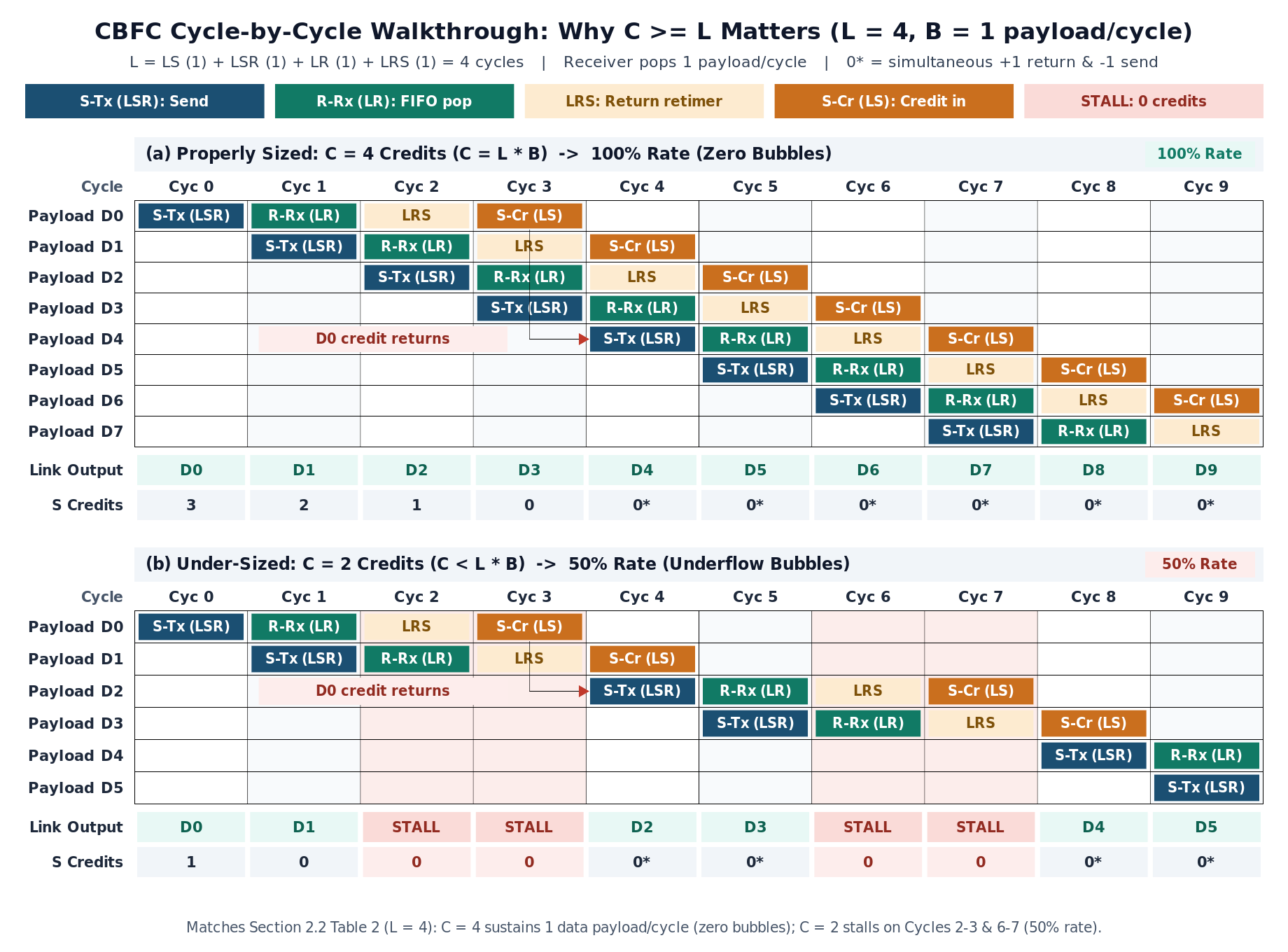}
  \caption{Cycle-by-Cycle CBFC Walkthrough for $L = 4, B = 1$ payload/cycle---Properly Sized ($C = 4$, 100\% rate) vs.\ Under-Sized ($C = 2$, 50\% rate), matching Table~\ref{tab:cbfc_walkthrough}.}
  \label{fig:cbfc_c4_vs_c2}
\end{figure*}

To see why under-sizing $C$ collapses throughput, trace a simple link with $B = 1$ payload/cycle and $L = 4$ cycles ($\mathrm{LSR} = 1$, $\mathrm{LR} = 1$, $\mathrm{LRS} = 1$, $\mathrm{LS} = 1$), assuming Receiver pops 1 payload/cycle. Table~\ref{tab:cbfc_walkthrough} compares $C = 4$ (properly sized) against $C = 2$ (under-sized). With $C = 4$, the credit from \sig{D0} arrives on the exact cycle Sender runs out of initial credits---achieving 100\% link utilization~\cite{dally2004,kung1995}. With $C = 2$, Sender runs dry on Cycle~2 and stalls for two cycles every burst, cutting bandwidth in half (50\% utilization), as illustrated cycle-by-cycle in Fig.~\ref{fig:cbfc_c4_vs_c2}.

\begin{table*}[!t]
\centering
\caption{Cycle-by-Cycle CBFC Walkthrough ($L = 4, B = 1$): $C = 4$ vs.\ $C = 2$}
\label{tab:cbfc_walkthrough}
\renewcommand{\arraystretch}{1.15}
\footnotesize
\begin{tabularx}{0.92\textwidth}{@{}c X X X@{}}
\toprule
\textbf{Cycle} & \textbf{Sender Action \& Credits ($C = 4$)} & \textbf{Credit Return at Sender ($C = 4$)} & \textbf{Sender Action \& Credits ($C = 2$)} \\
\midrule
0 & Send \sig{D0} ($4 \rightarrow 3$) & None & Send \sig{D0} ($2 \rightarrow 1$) \\
1 & Send \sig{D1} ($3 \rightarrow 2$) & None (\sig{D0} at Receiver) & Send \sig{D1} ($1 \rightarrow 0$) \\
2 & Send \sig{D2} ($2 \rightarrow 1$) & None (\sig{D0} credit in $\mathrm{LRS}$) & \cellcolor{stallBg}\textbf{\color{stallRed}STALL --- Bubble (0)} \\
3 & Send \sig{D3} ($1 \rightarrow 0$) & \sig{D0} credit reaches Sender ($\mathrm{LS}$) & \cellcolor{stallBg}\textbf{\color{stallRed}STALL --- Bubble (0)} \\
4 & Send \sig{D4} ($0 \rightarrow 0$, $+1/-1$) & \sig{D0} credit active; \sig{D1} arrives & Send \sig{D2} ($0 \rightarrow 0$, $+1/-1$) \\
5 & Send \sig{D5} ($0 \rightarrow 0$, $+1/-1$) & \sig{D1} credit active (100\% rate) & Send \sig{D3} ($0 \rightarrow 0$, $+1/-1$) \\
\bottomrule
\end{tabularx}
\end{table*}

\subsection{Three Structural Limitations of CBFC}

\begin{enumerate}
  \item \textbf{Strict In-Order FIFO Storage:} Data payloads enter and exit Receiver's buffer in strict FIFO order---neither Sender nor Receiver can index entries randomly.
  \item \textbf{Upstream Head-of-Line (HoL) Blocking:} If Sender fetches from variable-latency HBM or DDR, out-of-order returns cannot be streamed immediately; Sender must buffer later data payloads in an expensive sender-side reorder buffer (ROB) until all earlier data payloads arrive~\cite{karol1987}.
  \item \textbf{Destructive Reads (Destructive Pop):} Reading an entry from a FIFO is a destructive pop---advancing the read pointer immediately releases that slot to be overwritten by incoming data, so the receiver compute core cannot re-read or reuse the same data payload across multiple cycles without copying it into separate shadow storage.
\end{enumerate}

% ============================================================================
\section{Windowed Bulk-Commit Flow Control}
% ============================================================================

\subsection{Interface, Four Pointers \& Pre-Allocation Flow Control}

To eliminate sender-side reorder buffers and support multi-pass compute reuse, the windowed bulk-commit protocol replaces Receiver's FIFO with an addressable 1R1W (pseudo-dual-port) or banked SRAM of depth $N = \text{\sig{SRAM\_NUM\_ENTRIES}}$ so concurrent writes and compute reads never collide on the same port. In a typical AI accelerator, for example, a matrix-multiplication core repeatedly reads weight or activation entries from the committed SRAM window in arbitrary, non-sequential order across multiple compute passes before releasing the tile~\cite{sze2020}. Sender eliminates the wide data-payload reorder buffer (retaining only lightweight per-request tracking metadata such as request IDs, destination offsets, and completion counters/bitmaps): as variable-latency HBM/DDR data payloads arrive out of order, Sender streams them immediately to Receiver.

\begin{itemize}
  \item \textbf{Interface Signals:} Forward 1-bit \sig{Valid}, data bus (\sig{DATA\_WIDTH}), \sig{Write Address Offset} ($\lceil \log_2(N) \rceil$ bits), 1-bit \sig{Credit Update Enable}, and \sig{Number of Credits} (sized to the maximum single-cycle commit batch, typically $\le N_{\mathrm{tile}} < N$, up to $\lceil \log_2(N) \rceil$ bits); backward 1-bit \sig{Tile Done}.
  \item \textbf{Four Receiver Pointers:} Active Write Pointer ($\mathrm{AWP}$), Credit Write Pointer ($\mathrm{CWP}$), Active Read Pointer ($\mathrm{ARP}$), and Credit Read Pointer ($\mathrm{CRP}$), reset to zero or programmed base addresses. $\mathrm{CWP}$ and $\mathrm{CRP}$ carry one extra most-significant-bit (MSB) wrap bit ($\lceil \log_2(N) \rceil + 1$ bits) to distinguish full from empty (Section~\ref{sec:dv})~\cite{cummings2002}.
  \item \textbf{Pre-Allocation Before HBM Fetch:} Here, a tile ($N_{\mathrm{tile}}$ entries) is the minimum block of data payloads that the downstream compute engine needs as a unit to execute its work. Because Sender has no internal queue to hold returning HBM data, Sender maintains a free-tile counter initialized to the number of tiles in Receiver's SRAM ($N / N_{\mathrm{tile}}$). Sender reserves (decrements) a free tile before issuing HBM read requests, guaranteeing an SRAM slot is pre-booked for every in-flight fetch. Note that pre-allocation guarantees SRAM capacity, not instantaneous write bandwidth: if multiple memory channels return data on the same cycle, the design still needs write-port arbitration or banked/multi-port SRAMs. When free tiles hit zero, Sender backpressures new tile reservations until \sig{Tile Done} arrives (HBM requests for already-reserved tiles still proceed normally).
\end{itemize}

Putting these signals and pointers together, four core hardware mechanisms define this architecture:
\begin{itemize}
  \item \textbf{Windowed:} The receiver exposes a bounded active window ($[\mathrm{CRP}, \mathrm{CWP})$) of committed data payloads for compute reads while the sender concurrently fills a separate uncommitted region ahead of $\mathrm{CWP}$, preventing read/write collisions.
  \item \textbf{Random-Offset:} Each incoming data payload carries an explicit \sig{Write Address Offset} relative to $\mathrm{CWP}$, allowing the receiver to write out-of-order arrivals directly into their final SRAM slots without a sender-side reorder buffer.
  \item \textbf{Bulk-Commit:} Instead of validating entries one by one, the sender advances $\mathrm{CWP}$ in a single coarse batch (\sig{Number of Credits}) once an entire contiguous tile or sub-tile has landed, slashing control-plane signaling.
  \item \textbf{Circular Buffer:} The physical receiver SRAM wraps back to address 0 after reaching depth $N$ (modulo-$N$ indexing), enabling continuous slot reuse as $\mathrm{CRP}$ advances and frees completed tiles.
\end{itemize}

\subsection{Pointer Arithmetic, Wrap-Around \& Partial Final Tiles}

On each incoming valid data payload, Receiver computes the physical SRAM write address:
\begin{equation}
  \mathrm{AWP} = (\mathrm{CWP} + \text{\sig{Write Address Offset}}) \bmod N.
\end{equation}
For any generic SRAM depth $N$ (such as 48 or 64), modulo wrap-around uses conditional subtraction (if $\ge N$, subtract $N$); when $N$ happens to be a power of two, this simplifies to lower-bit truncation. Because $\mathrm{AWP}$ is computed relative to $\mathrm{CWP}$, data writes and \sig{Credit Update Enable} pulses must arrive in order on the forward link. Sender tracks a local copy of $\mathrm{CWP}$ ($\mathrm{CWP}_{\mathrm{sender}}$) to compute each \sig{Write Address Offset}: writes sent before a commit arrive while Receiver still holds the old $\mathrm{CWP}$, and writes sent after a commit arrive after Receiver updates $\mathrm{CWP}$. Once a contiguous batch (a tile or sub-tile) has landed completely, Sender pulses \sig{Credit Update Enable} with \sig{Number of Credits}, advancing the committed frontier (toggling its MSB wrap bit on wrap):
\begin{equation}
  \mathrm{CWP}_{\mathrm{new}} = (\mathrm{CWP}_{\mathrm{old}} + \text{\texttt{\footnotesize Number of Credits}}) \bmod N.
\end{equation}

Entries inside $[\mathrm{CRP}, \mathrm{CWP})$ are now valid and visible to the Receiver. The receiver scheduler reads entries out of order and reuses them across multiple passes via
\begin{equation}
  \mathrm{ARP} = (\mathrm{CRP} + \text{\sig{Read Address Offset}}) \bmod N.
\end{equation}
Once Receiver finishes processing an entire programmable tile ($N_{\mathrm{tile}}$ entries), it advances $\mathrm{CRP}_{\mathrm{new}} = (\mathrm{CRP}_{\mathrm{old}} + N_{\mathrm{tile}}) \bmod N$ (toggling its MSB wrap bit on wrap) and pulses 1-bit \sig{Tile Done} back to Sender, incrementing Sender's free-tile counter. At the end of a workload when fewer than $N_{\mathrm{tile}}$ entries remain, designs either zero-pad the final tile or send a partial \sig{Number of Credits} paired with a last-tile/programmed remainder size so $\mathrm{CRP}$ advances and still pulses \sig{Tile Done}.

\textbf{Multi-Stream Shared SRAM:} When multiple streams share one physical Receiver SRAM, each stream is assigned its own software-programmable address space (base and depth) treated as an independent circular buffer with its own four pointers ($\mathrm{AWP}$, $\mathrm{CWP}$, $\mathrm{ARP}$, $\mathrm{CRP}$). Adding a \sig{stream\_type} signal on the Sender-to-Receiver interface (and backward \sig{Tile Done}) selects which stream's pointers update.

\subsection{Concrete 4-Step Pointer Walkthrough}

\begin{figure*}[!t]
  \centering
  \includegraphics[width=0.84\textwidth]{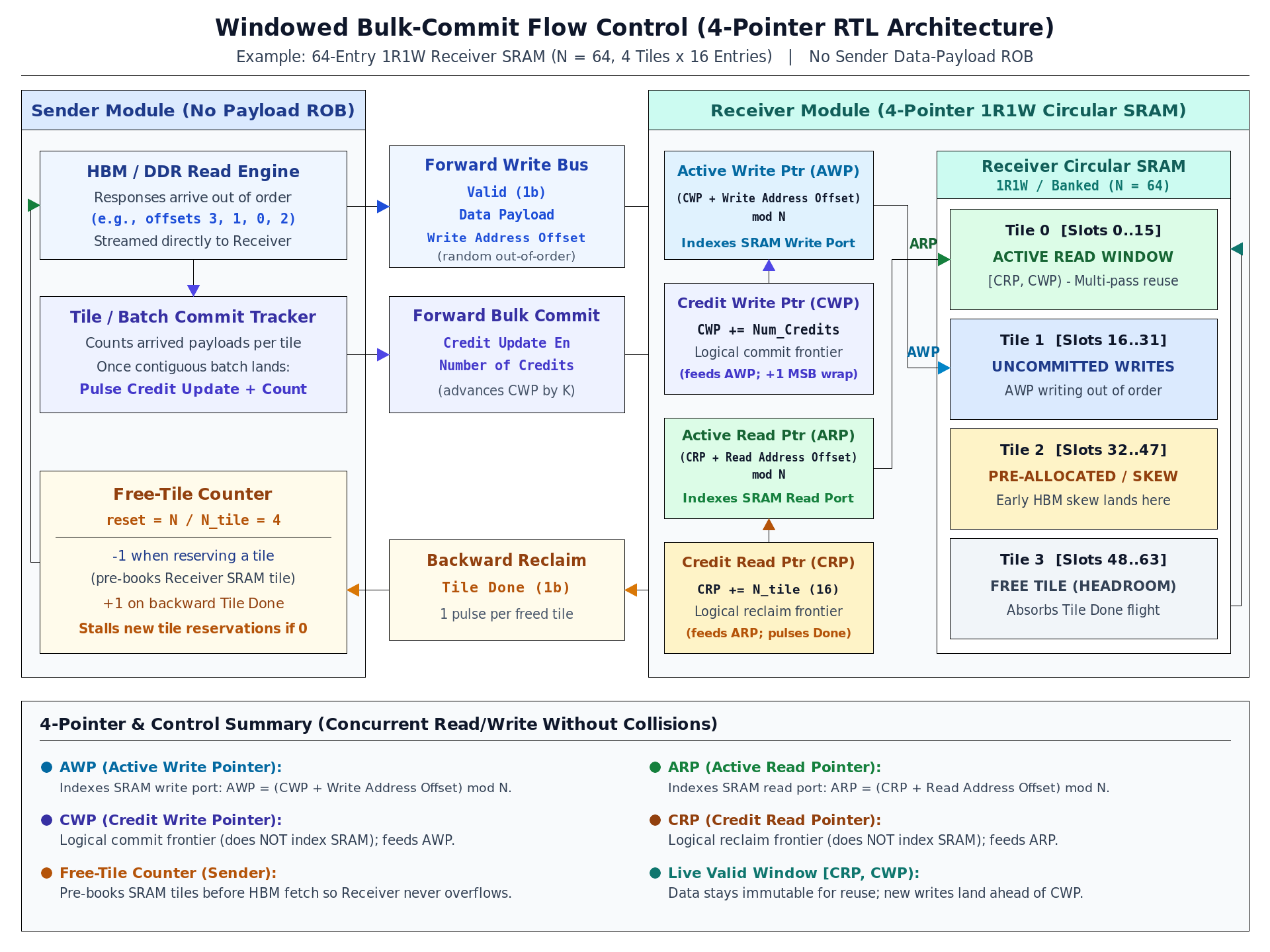}
  \caption{Windowed Bulk-Commit Flow Control (4-Pointer RTL Architecture \& 64-Entry 4-Tile Random-Offset Circular Receiver SRAM; only Active Pointers AWP and ARP index the SRAM ports).}
  \label{fig:windowed_arch}
\end{figure*}

Trace a 64-entry SRAM divided into 4 tiles of 16 entries ($N = 64$, $N_{\mathrm{tile}} = 16$, reset $\mathrm{CWP} = \mathrm{CRP} = 0$, Sender free tiles $= 4$), illustrated in Fig.~\ref{fig:windowed_arch}:
\begin{enumerate}
  \item \textbf{Out-of-Order Write:} Sender reserves Tile~0 (\sig{free\_tiles}: $4 \rightarrow 3$) and issues HBM reads. Responses return out of order for offsets 3, 1, 0, 2 and write directly to SRAM slots 3, 1, 0, 2 ($\mathrm{AWP} = (0 + \text{\sig{Write Address Offset}}) \bmod 64$). $\mathrm{CWP}$ stays 0, so the Receiver still sees 0 valid entries.
  \item \textbf{Bulk Commit:} Once all 16 entries (0--15) arrive, Sender pulses \sig{Credit Update Enable = 1} with \sig{Number of Credits = 16}. $\mathrm{CWP}$ jumps $0 \rightarrow 16$, making $\mathrm{CWP} - \mathrm{CRP} = 16$ entries valid.
  \item \textbf{Overlapped Write \& Multi-Pass Reuse:} Sender reserves Tile~1 (\sig{free\_tiles}: $3 \rightarrow 2$) and writes out of order at $\mathrm{AWP} = (16 + \text{\sig{Write Address Offset}}) \bmod 64$, while Receiver concurrently reads and reuses Tile~0 (0--15) out of order via $\mathrm{ARP} = (0 + \text{\sig{Read Address Offset}}) \bmod 64$.
  \item \textbf{Coarse Tile Reclaim:} When Receiver finishes Tile~0, $\mathrm{CRP}$ jumps $0 \rightarrow 16$ and Receiver pulses \sig{Tile Done = 1}, incrementing Sender's free-tile counter ($2 \rightarrow 3$) so Tile~0's slots can be reused after circular wrap-around.
\end{enumerate}

% ============================================================================
\section{Architectural Duality \& Core Microarchitectural Trade-Offs}
% ============================================================================

\subsection{Semantic Inversion \& HoL Relocation}

Comparing Section~II and Section~III exposes an architectural duality with inverted control flow:
\begin{itemize}
  \item \textbf{Inverted Credit Direction:} In CBFC, credits flow \emph{backward} as fine-grained free-space tokens (\sig{Credit Return}). In the windowed bulk-commit protocol, forward \sig{Credit Update Enable} publishes bulk data validity, while backward \sig{Tile Done} acts as coarse-grained space release.
  \item \textbf{Latency Decoupling:} CBFC ties credit count $C$ tightly to per-payload retimer latency $L$. The windowed bulk-commit protocol pipelines individual writes independently of per-payload returns; sustained throughput instead depends on coarse \sig{Tile Done} round-trip latency ($L_{\mathrm{tile}}$) relative to tile compute time.
  \item \textbf{HoL Relocation:} Removing Sender's reorder buffer shifts HoL blocking to Receiver's commit frontier---if one early offset stalls in HBM (i.e., the offset is an HBM Straggler), later completed entries in the same tile remain idle in SRAM until \sig{Credit Update Enable} can fire (Fig.~\ref{fig:hol_buckets}, Panel~A)~\cite{karol1987}.
\end{itemize}

\textbf{HBM Straggler:} When Sender issues a batch of read requests for a tile (for example, offsets 0--15), those requests travel across different HBM channels, banks, and on-chip interconnect paths~\cite{jedec235}. While most responses return quickly, a single request---called a \emph{straggler}---can be delayed by tens of cycles due to an HBM bank conflict, a row-buffer miss (precharge/activate penalty), a periodic DRAM refresh, or fabric arbitration congestion. Even if offsets 1--15 have already arrived and written into Receiver's SRAM, Sender cannot pulse \sig{Credit Update Enable} to advance $\mathrm{CWP}$ until that one late straggler at offset~0 finally lands. When multiple requests in the same batch are delayed concurrently, their HBM latencies overlap in parallel---so $\mathrm{CWP}$ commit (and therefore $\Delta_{\mathrm{skew}}$ in Section~\ref{sec:sizing}) is governed by the single longest (worst-case) straggler in the batch rather than the sum of individual delays.

\subsection{Buffer Sizing: Tile-Conservation Model \& Worked Sizing Examples}
\label{sec:sizing}

\textbf{The Golden Rule---Keep Compute Busy, Not the Link:} When sizing a receiver SRAM, the goal is to have 100\% compute utilization (Receiver compute never starves waiting for a tile), not keeping the wire link busy 100\% of the time. If Receiver compute drains tiles slower than the link can deliver them, Sender pausing cleanly when \sig{free\_tiles == 0} is healthy and expected---adding extra SRAM cannot speed up a compute-bound engine.

Define the idealized effective compute consumption rate as
\begin{equation}
  B_{\mathrm{eff}} = \min\!\left(B_{\mathrm{link}},\; \frac{N_{\mathrm{tile}}}{T_{\mathrm{comp}}}\right),
\end{equation}
where $B_{\mathrm{link}}$ is peak link bandwidth (payloads/cycle), $N_{\mathrm{tile}}$ is tile size, and $T_{\mathrm{comp}}$ is the number of cycles Receiver takes to finish computing one tile (this represents an upper bound assuming steady memory supply and sufficient SRAM write bandwidth). Define $L_{\mathrm{tile}} = \mathrm{LRS} + \mathrm{LS} + \mathrm{LSR} + \mathrm{LR}$ as the round-trip flight time from Receiver pulsing \sig{Tile Done} until the first unlocked forward data payload lands at Receiver. Using these definitions, the baseline minimum buffer equations for the two protocols are:
\begin{itemize}
  \item \textbf{CBFC Minimum Depth:} $D_{\mathrm{CBFC\_min}} = \lceil L \cdot B_{\mathrm{link}} \rceil$. Over a 12-cycle loop ($\mathrm{LSR} = 4$, $\mathrm{LRS} = 4$, $\mathrm{LR} = 2$, $\mathrm{LS} = 2$) at $B_{\mathrm{link}} = 1$ payload/cycle, CBFC needs 12 entries, because every popped data payload frees its own slot immediately.
  \item \textbf{Windowed SRAM Tile-Conservation Floor:} Because Sender reserves and Receiver frees whole tiles, sizing depends on how long a freed tile takes to refill ($T_{\mathrm{refill}}$) versus how long Receiver takes to compute one tile ($T_{\mathrm{comp}}$):
  \begin{equation}
    T_{\mathrm{refill}} = L_{\mathrm{tile}} + \frac{N_{\mathrm{tile}}}{B_{\mathrm{link}}} + \Delta_{\mathrm{skew}},
  \end{equation}
  \begin{equation}
    W_{\min} = 1 + \left\lceil \frac{T_{\mathrm{refill}}}{T_{\mathrm{comp}}} \right\rceil, \qquad D_{\mathrm{win\_min}} = N_{\mathrm{tile}} \cdot W_{\min}.
  \end{equation}
  Under steady memory supply and overlapping refills, this means 1 active tile in compute plus enough refill tiles in flight to cover $T_{\mathrm{refill}}$ cycles. Committing smaller sub-tiles (even $K_{\mathrm{commit}} = 1$) does not reduce $W_{\min}$ when compute still requires a full tile before pulsing \sig{Tile Done}.
\end{itemize}

\begin{figure*}[!t]
  \centering
  \includegraphics[width=0.79\textwidth]{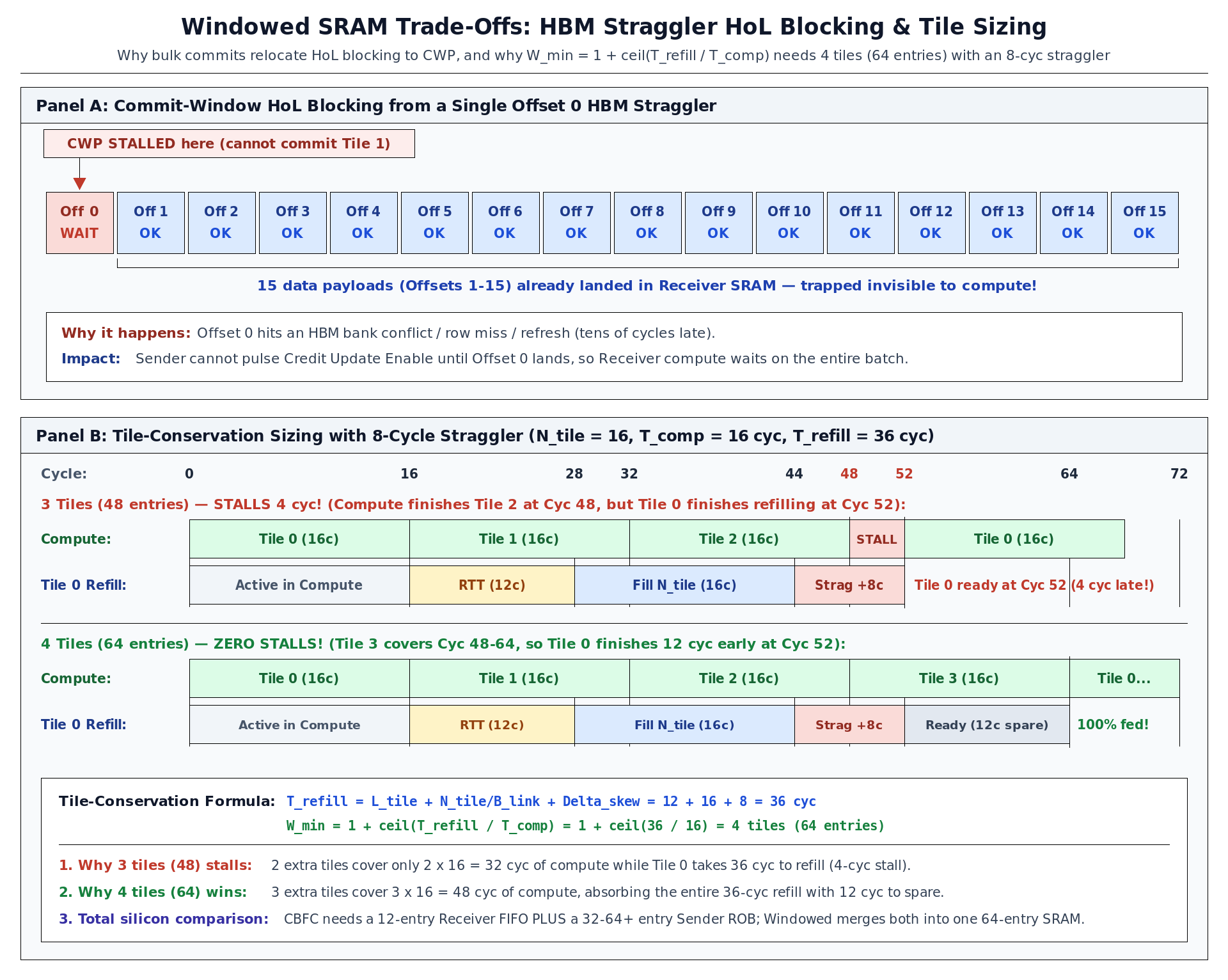}
  \caption{Windowed SRAM Trade-Offs---Panel~A: Commit-Window HoL Blocking from a Single Offset~0 HBM Straggler; Panel~B: Tile-Conservation Sizing with an 8-Cycle Straggler ($T_{\mathrm{refill}} = 36$ cycles vs.\ $T_{\mathrm{comp}} = 16$ cycles $\rightarrow$ 3 Tiles Stall 4 Cycles vs.\ 4 Tiles = 64 Entries Run Stall-Free).}
  \label{fig:hol_buckets}
\end{figure*}

\begin{figure*}[!t]
  \centering
  \includegraphics[width=0.76\textwidth]{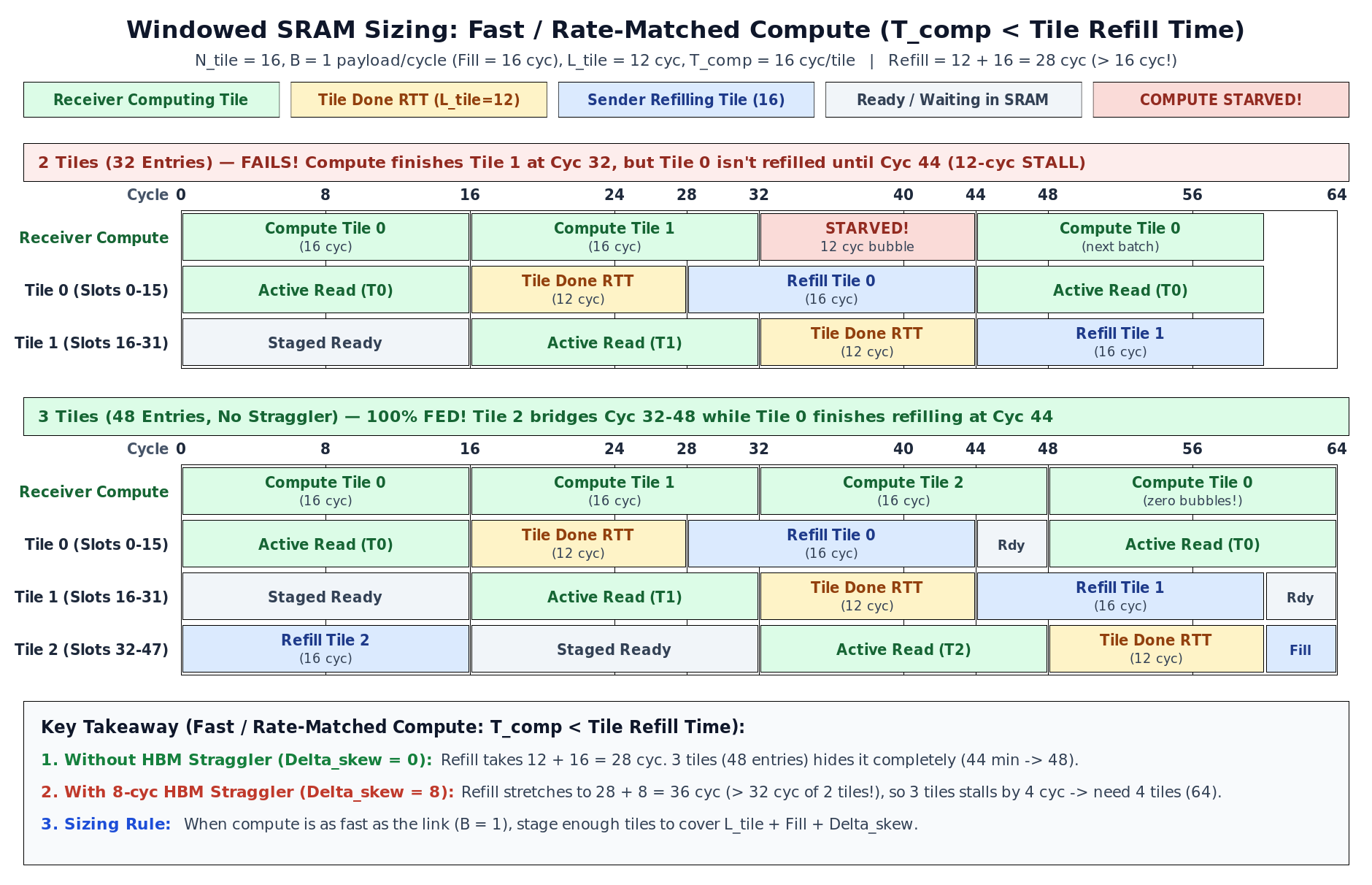}
  \caption{Windowed SRAM Sizing---Fast / Rate-Matched Compute ($T_{\mathrm{comp}} < \text{Tile Refill Time}$): 2 Tiles Starve Compute by 12 Cycles vs.\ 3 Tiles (No Straggler) Sustain 100\% Compute Utilization.}
  \label{fig:fast_compute}
\end{figure*}

To see how $B_{\mathrm{eff}}$ and $T_{\mathrm{comp}}$ determine the actual number of SRAM tiles needed to keep compute 100\% fed, compare the two operating regimes below:

\textbf{Regime 1---Link-Bound / Rate-Matched Compute ($T_{\mathrm{comp}} < \text{Tile Refill Time}$):} Here Receiver computes a tile as fast as the link fills it ($T_{\mathrm{comp}} = 16$ cycles for $N_{\mathrm{tile}} = 16$ at $B_{\mathrm{link}} = 1$, so $B_{\mathrm{eff}} = 1.0$ payload/cycle). Refilling a freed tile takes $L_{\mathrm{tile}}\,(12) + \text{Tile Fill}\,(16) = 28$ cycles without a straggler, or $28 + 8 = 36$ cycles with an 8-cycle HBM straggler---longer than the 16-cycle compute time, so 2-tile ping-pong starves the compute engine by 12 cycles (Fig.~\ref{fig:fast_compute}):
\begin{itemize}
  \item \textbf{Example A---Without HBM Straggler ($\Delta_{\mathrm{skew}} = 0$):} $T_{\mathrm{refill}} = 12 + 16 + 0 = 28$ cycles, so $W_{\min} = 1 + \lceil 28 / 16 \rceil = 3$ tiles ($D_{\mathrm{win\_min}} = 48$ entries). While Tile~0 refills over 28 cycles, Receiver stays busy computing Tile~1 and Tile~2 ($2 \cdot 16 = 32$ cycles), so Tile~0 finishes 4 cycles early with zero stalls (Fig.~\ref{fig:fast_compute}).
  \item \textbf{Example B---With an 8-Cycle HBM Straggler ($\Delta_{\mathrm{skew}} = 8$):} $T_{\mathrm{refill}} = 12 + 16 + 8 = 36$ cycles, so $W_{\min} = 1 + \lceil 36 / 16 \rceil = 4$ tiles ($D_{\mathrm{win\_min}} = 64$ entries). With only 3 tiles (48 entries), Receiver finishes Tiles~1 and 2 after 32 cycles---stalling for 4 cycles ($36 - 32$) waiting for Tile~0 to finish refilling. Upgrading to 4 tiles (64 entries) gives $3 \cdot 16 = 48$ cycles of compute cover, hiding the full 36-cycle refill with 12 cycles to spare (Fig.~\ref{fig:hol_buckets}, Panel~B).
\end{itemize}

\begin{figure*}[!t]
  \centering
  \includegraphics[width=0.76\textwidth]{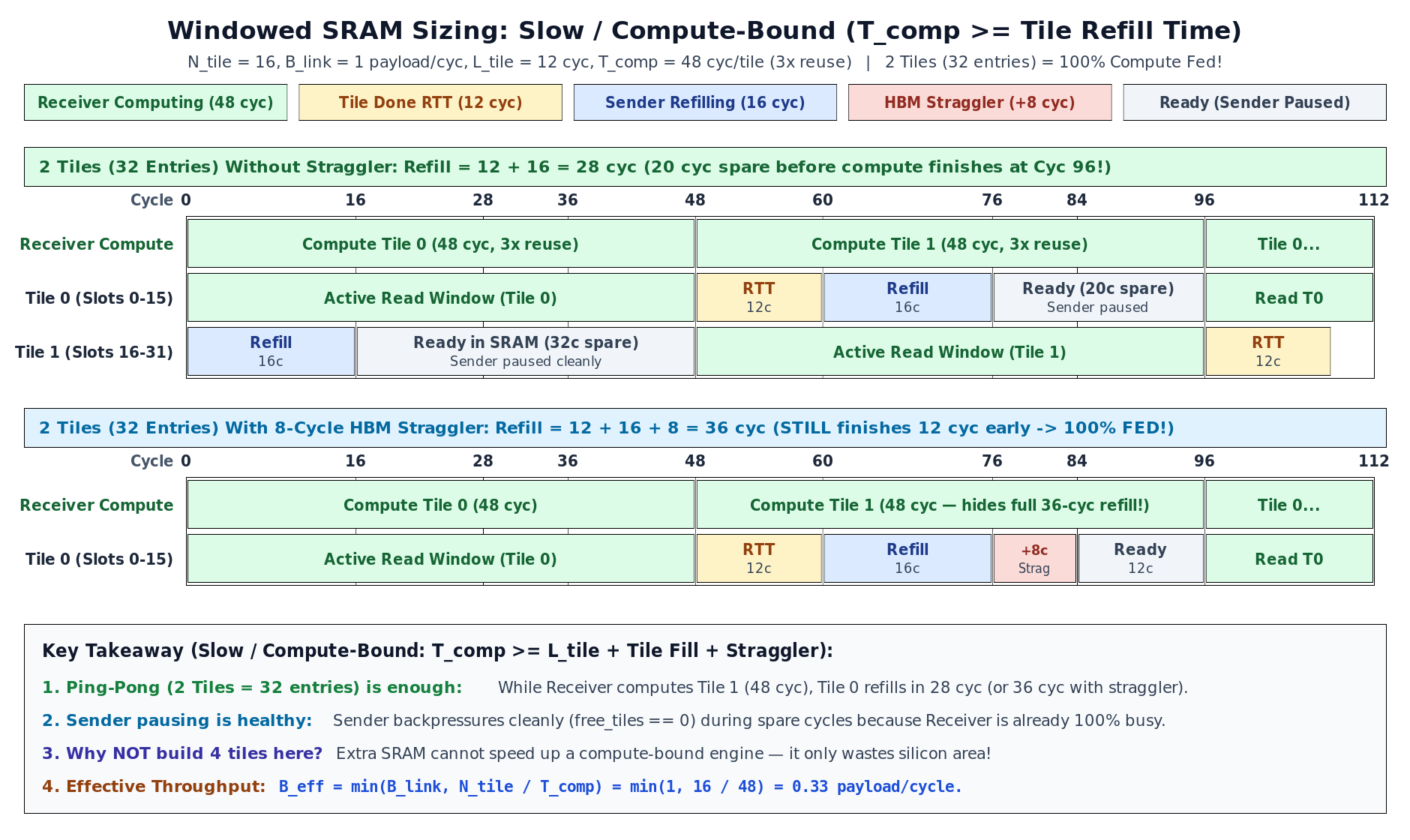}
  \caption{Windowed SRAM Sizing---Slow / Compute-Bound ($T_{\mathrm{comp}} \ge \text{Tile Refill Time}$): 2-Tile Ping-Pong (32 Entries) Keeps Compute 100\% Fed Both Without Straggler (28-Cycle Refill) and With an 8-Cycle Straggler (36-Cycle Refill).}
  \label{fig:compute_bound}
\end{figure*}

\textbf{Regime 2---Compute-Bound ($T_{\mathrm{comp}} \ge \text{Tile Refill Time}$, Multi-Pass Reuse):} Suppose Receiver reuses each 16-entry tile across 3 compute passes so $T_{\mathrm{comp}} = 48$ cycles/tile ($B_{\mathrm{eff}} = 16 / 48 = 0.33$ payload/cycle). Because $T_{\mathrm{comp}}$ (48 cycles) is longer than the entire tile refill time---both without a straggler ($12 + 16 = 28$ cycles) and with an 8-cycle straggler ($12 + 16 + 8 = 36$ cycles)---Sender finishes refilling Tile~0 while Receiver is still busy computing Tile~1, then pauses cleanly (\sig{free\_tiles == 0}) for the remaining 12--20 spare cycles. Classic 2-tile ping-pong (32 entries) keeps compute 100\% fed; building 4 tiles here only wastes silicon area (Fig.~\ref{fig:compute_bound}).

\textbf{Simple Sizing Rule of Thumb:} Compute $T_{\mathrm{refill}} = L_{\mathrm{tile}} + N_{\mathrm{tile}} / B_{\mathrm{link}} + \Delta_{\mathrm{skew}}$ and size to $W_{\min} = 1 + \lceil T_{\mathrm{refill}} / T_{\mathrm{comp}} \rceil$ tiles ($D_{\mathrm{win\_min}} = N_{\mathrm{tile}} \cdot W_{\min}$, valid for any generic SRAM depth $N$ such as 32, 48, or 64 entries). In the compute-bound regime ($T_{\mathrm{comp}} \ge T_{\mathrm{refill}}$), $\lceil T_{\mathrm{refill}} / T_{\mathrm{comp}} \rceil = 1$, so this simplifies directly to $W_{\min} = 2$ tiles (classic double-buffering).

\textbf{Where the Silicon Actually Goes:} On an ordered streaming link without reuse, CBFC wins decisively (12 entries vs.\ 48--64). Once Sender fetches from variable-latency HBM/DDR, however, CBFC hides a 32--64+ entry flip-flop reorder buffer inside the sender. The windowed bulk-commit protocol eliminates that wide sender data-payload ROB (retaining only lightweight per-request tracking metadata) and consolidates both reordering and multi-pass compute reuse into a single dense 1R1W/banked receiver SRAM.

\subsection{Commit-Window HoL Blocking \& Wire vs.\ Signaling Trade-Off}

\begin{itemize}
  \item \textbf{Straggler HoL vs.\ Multi-VC CBFC:} In the windowed bulk-commit protocol, a single straggler at offset~0 freezes offsets 1--15 in SRAM until offset~0 lands (Fig.~\ref{fig:hol_buckets}, Panel~A). Single-channel CBFC pushes this stall into the sender ROB, whereas multi-Virtual-Channel (multi-VC) CBFC isolates independent flows onto separate credit pools so VC0 never blocks VC1~\cite{dally2004}. Windowed designs limit straggler impact by keeping $K_{\mathrm{commit}}$ modest (sub-tile commits), overlapping 2--4 tiles, or adding per-slot valid bitmasks.
  \item \textbf{Wire Width vs.\ Control Event Rate:} CBFC minimizes routing (\sig{Valid}, \sig{Data Payload}, 1-bit \sig{Credit Return}) at the cost of signaling \sig{Credit Return} on every popped data payload. The windowed bulk-commit protocol adds up to $2\lceil \log_2(N) \rceil + 1$ forward wires (\sig{Write Address Offset}, \sig{Credit Update Enable}, \sig{Number of Credits}), cutting forward commit events by $1 / K_{\mathrm{commit}}$ and backward \sig{Tile Done} pulses by $1 / N_{\mathrm{tile}}$ (note that event-rate reduction does not automatically guarantee lower total dynamic power, since the wider forward address bus also switches).
\end{itemize}

% ============================================================================
\section{Comparison Matrix \& Protocol Selection Guide}
% ============================================================================

Table~\ref{tab:comparison} summarizes the core microarchitectural and verification differences between the two protocols, and Table~\ref{tab:selection} maps common hardware scenarios to the right choice.

\begin{table*}[!t]
\centering
\caption{Side-by-Side Protocol Comparison Matrix}
\label{tab:comparison}
\renewcommand{\arraystretch}{1.12}
\footnotesize
\begin{tabularx}{\textwidth}{@{}l >{\raggedright\arraybackslash}X >{\raggedright\arraybackslash}X@{}}
\toprule
\textbf{Dimension} & \textbf{Credit-Based Flow Control (CBFC)} & \textbf{Windowed Bulk-Commit Flow Control} \\
\midrule
Best Fit & Ordered links, NoCs, die-to-die fabrics & HBM/DDR-to-SRAM pipelines, tile compute \\
Granularity & Fine-grained (1 credit per data payload) & Coarse-grained ($K_{\mathrm{commit}} / N_{\mathrm{tile}}$) \\
Control Flow & Backward free-space (\sig{Credit Return}) & Forward commit (\sig{Credit Update}); backward \sig{Tile Done} \\
Order \& Reuse & Strict FIFO; destructive pop & Out-of-order writes; random \& multi-pass reads \\
Receiver Storage & Small flip-flop FIFO ($\ge C$) & Dense 1R1W or banked SRAM ($\ge 2$ tiles, typically 2--4) \\
Min Buffer & $\lceil L \cdot B \rceil$ & $N_{\mathrm{tile}} \cdot (1 + \lceil T_{\mathrm{refill}} / T_{\mathrm{comp}} \rceil)$ \\
HoL Blocking & Sender ROB (or multi-VC isolated) & Receiver commit frontier (straggler stalls $\mathrm{CWP}$) \\
Wires vs.\ Rate & Minimal wires; per-payload pulse & Wider forward bus; control cut by $1/K_{\mathrm{commit}}$ \& $1/N_{\mathrm{tile}}$ \\
DV Complexity & Low (cycle-exact credit SVAs) & Medium--High (shadow SRAM scoreboard, wrap checks) \\
\bottomrule
\end{tabularx}
\end{table*}

\begin{table*}[!t]
\centering
\caption{Practical Protocol Selection Guide}
\label{tab:selection}
\renewcommand{\arraystretch}{1.12}
\footnotesize
\begin{tabularx}{\textwidth}{@{}>{\raggedright\arraybackslash}p{0.18\textwidth} >{\raggedright\arraybackslash}p{0.23\textwidth} >{\raggedright\arraybackslash}X >{\raggedright\arraybackslash}p{0.24\textwidth}@{}}
\toprule
\textbf{Hardware Scenario} & \textbf{Recommended Protocol} & \textbf{Sizing Rule} & \textbf{Primary DV Check} \\
\midrule
Ordered Streaming / NoC & Pure CBFC & $\mathrm{FIFO} \ge \lceil L \cdot B \rceil$ & Credit conservation SVA \& idle drain \\
HBM/DDR to Compute SRAM & Windowed Bulk-Commit Flow Control & $N_{\mathrm{tile}} \cdot (1 + \lceil T_{\mathrm{refill}} / T_{\mathrm{comp}} \rceil)$ & Same-cycle precedence; MSB wrap bit \\
Multi-Pass Tile Reuse & Windowed Bulk-Commit Flow Control & $\ge 2$ tiles (typically 2--4; 1R1W or banked SRAM) & Data stability in $[\mathrm{CRP}, \mathrm{CWP})$ across reads \\
Independent Multi-Flow Link & Multi-VC CBFC & Per-VC credit pool $\ge \lceil L \cdot B \rceil$ & Per-VC credit isolation \& deadlock freedom \\
\bottomrule
\end{tabularx}
\end{table*}

% ============================================================================
\section{Design \& Verification Checklist (Invariants \& SVA)}
\label{sec:dv}
% ============================================================================

\begin{figure*}[!t]
  \centering
  \includegraphics[width=0.73\textwidth]{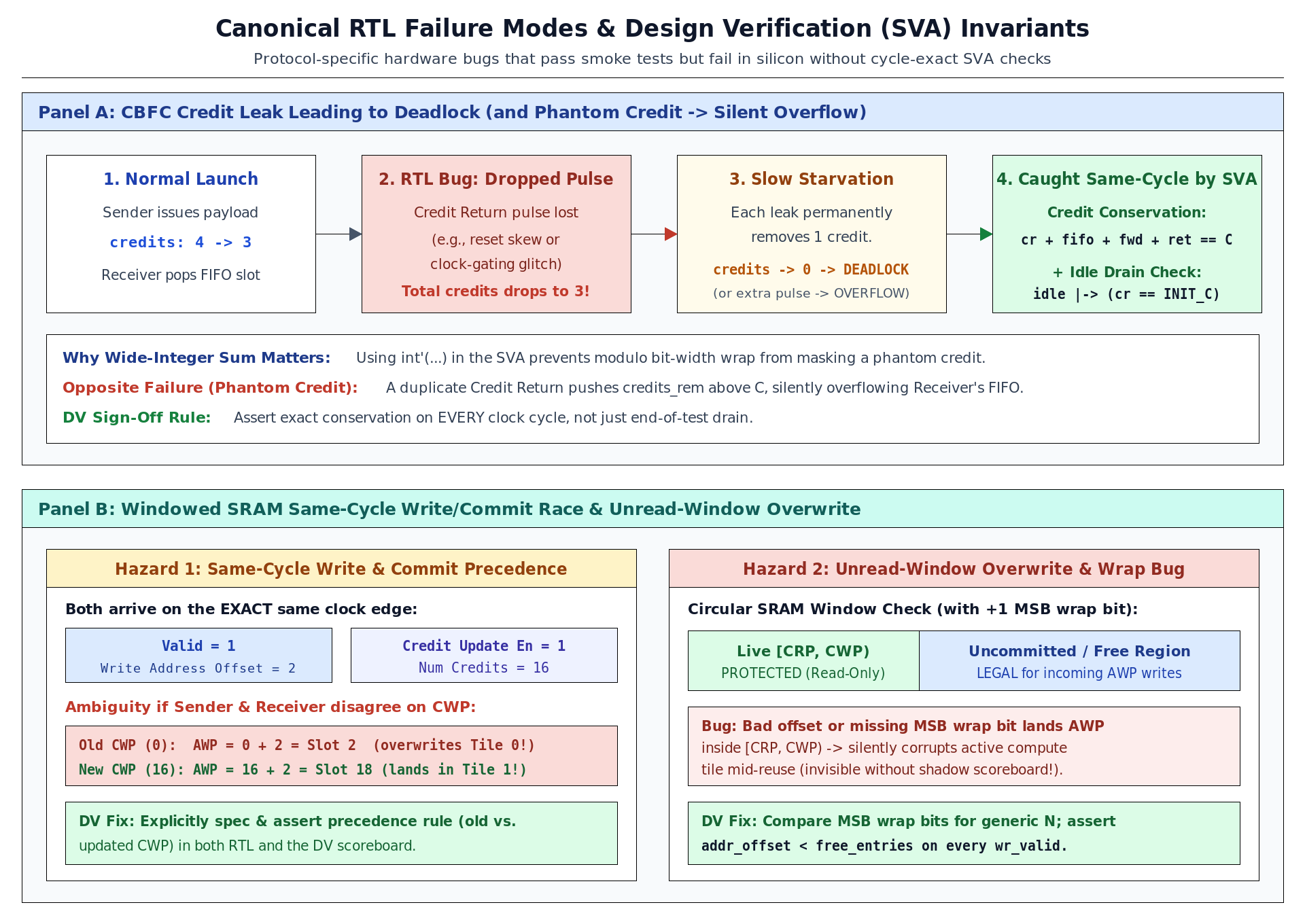}
  \caption{Canonical RTL Failure Modes \& Design Verification (SVA) Invariants---Panel~A: CBFC Credit Leak Leading to Deadlock; Panel~B: Windowed SRAM Same-Cycle Write/Commit Precedence Race \& Unread-Window Overwrite.}
  \label{fig:failure_modes}
\end{figure*}

Before RTL freeze or DV sign-off, verify these five hardware invariants (illustrated in Fig.~\ref{fig:failure_modes}):
\begin{enumerate}
  \item \textbf{CBFC Credit Conservation:} Assert $0 \le \mathrm{In\_Flight} \le C$, $C \le \mathrm{FIFO\_Depth}$, and cycle-exact credit conservation across forward and return pipelines every cycle~\cite{kung1994}.
  \item \textbf{CBFC Idle Reset Drain:} Confirm $\mathrm{Credits\_Remaining} == C$ whenever traffic drains to idle. If $\mathrm{Credits\_Remaining} < C$, at least one \sig{Credit Return} was lost (a leaked credit), permanently shrinking Sender's budget until the link deadlocks; if $\mathrm{Credits\_Remaining} > C$, a spurious \sig{Credit Return} was counted (a phantom credit), letting Sender launch more data payloads than Receiver's FIFO can hold (silent FIFO overflow).
  \item \textbf{Same-Cycle Write \& Commit Precedence:} Explicitly define and assert whether simultaneous \sig{Valid} (\sig{Write Address Offset}) and \sig{Credit Update Enable} (\sig{Number of Credits}) computes $\mathrm{AWP}$ from old or updated $\mathrm{CWP}$.
  \item \textbf{MSB Wrap Bit \& Shadow-Memory Scoreboard:} Size $\mathrm{CWP}/\mathrm{CRP}$ to $\lceil \log_2(N) \rceil + 1$ bits~\cite{cummings2002}. Use a DV shadow-memory scoreboard to assert incoming writes never hit committed slots in $[\mathrm{CRP}, \mathrm{CWP})$, reads stay inside $[\mathrm{CRP}, \mathrm{CWP})$, and reused data stays unchanged until $\mathrm{CRP}$ advances.
  \item \textbf{Pre-Allocation \& Partial-Tile Flush:} Assert Sender never reserves a new tile when \sig{free\_tiles == 0} (HBM read requests belonging to an already-reserved tile still proceed normally; gating reads directly on \sig{free\_tiles == 0} would strand the final reserved tile). Also verify end-of-stream partial tiles flush cleanly with matching pointer strides: when the final batch has fewer than $N_{\mathrm{tile}}$ entries (for example, 10 of 16), $\mathrm{CWP}$ and $\mathrm{CRP}$ must advance by the same stride---either the full physical tile size $N_{\mathrm{tile}}$ (via zero-padding or a valid-entry count) or a matching programmed remainder---and Receiver must still pulse \sig{Tile Done} once that partial tile finishes, so that tile credit is never permanently stranded from \sig{free\_tiles} and subsequent tile alignment stays intact.
\end{enumerate}

Listing~\ref{lst:sva} provides cycle-exact SystemVerilog Assertions~\cite{ieee1800} for generic SRAM depth $N$ with $\text{\sig{PTR\_W}} = \text{\sig{\$clog2(N) + 1}}$.

\begin{figure*}[!t]
\centering
\begin{minipage}{0.96\textwidth}
\refstepcounter{lstlisting}\label{lst:sva}%
{\centering\footnotesize Listing~\thelstlisting. Cycle-Exact SystemVerilog Assertions (Generic SRAM Depth $N$, \texttt{PTR\_W = \$clog2(N) + 1})~\cite{ieee1800}.\par\vspace{6pt}}
\begin{lstlisting}
// 1. CBFC: Cycle-exact credit conservation (wide sum prevents wrap)
//    fwd_pipe_cnt = valid payloads in LSR flops; ret_pipe_cnt = pulses in LRS flops
//    (without pipe counts, credits_rem + fifo_occ < INIT_CREDITS while in flight)
a_cbfc_credit_conservation: assert property (@(posedge clk) disable iff (!rst_n)
  (int'(credits_rem) + int'(fifo_occ) + int'(fwd_pipe_cnt) + int'(ret_pipe_cnt))
    == INIT_CREDITS);

// 2. Windowed SRAM (generic depth N, power-of-two or non-power-of-two):
//    Pointers store {wrap_bit, addr} with addr in [0, N-1].
//    Same MSB -> cwp_addr - crp_addr; different MSB -> N + cwp_addr - crp_addr.
localparam int ADDR_W = $clog2(N);
wire signed [31:0] live_entries = (cwp[ADDR_W] == crp[ADDR_W])
    ? (int'(cwp[ADDR_W-1:0]) - int'(crp[ADDR_W-1:0]))
    : (int'(N) + int'(cwp[ADDR_W-1:0]) - int'(crp[ADDR_W-1:0]));
wire signed [31:0] free_entries = int'(N) - live_entries;
//    Strictly < (never <=): offsets are 0-indexed [0 .. free_entries-1];
//    addr_offset == free_entries wraps directly onto CRP, overwriting live data!
a_win_sram_write_bounds: assert property (@(posedge clk) disable iff (!rst_n)
  wr_valid |-> (int'(addr_offset) < free_entries));
\end{lstlisting}
\end{minipage}
\end{figure*}

% ============================================================================
\section{Conclusion}
% ============================================================================

Traditional CBFC and Windowed Bulk-Commit Flow Control solve bounded-buffer flow control for opposite hardware workloads. CBFC is the clear winner on ordered streaming links where minimal wire count, small flip-flop FIFOs, and simple cycle-exact SVA verification matter most. Windowed Bulk-Commit Flow Control wins when upstream HBM/DDR returns arrive out of order or downstream compute requires random access and multi-pass reuse---trading wider forward buses, 1R1W/banked receiver SRAM area, and commit-frontier HoL sensitivity for eliminating the wide sender payload reorder buffer (leaving only lightweight tracking metadata) and sharply lower control-plane event rates.
\begin{itemize}
  \item \textbf{Count total system storage:} CBFC's smaller receiver FIFO often hides a large sender reorder buffer under variable-latency memory fetches.
  \item \textbf{Size by tile refill vs.\ compute time:} Windowed SRAMs require $W_{\min} = 1 + \lceil T_{\mathrm{refill}} / T_{\mathrm{comp}} \rceil$ tiles ($D_{\mathrm{win\_min}} = N_{\mathrm{tile}} \cdot W_{\min}$), not just wire latency $L \cdot B$.
  \item \textbf{Verify the protocol-specific hazards:} Focus on credit conservation and idle drain for CBFC; focus on same-cycle precedence, MSB wrap bits, pre-allocation bounds, and shadow-memory scoreboards for windowed buffers.
\end{itemize}

\FloatBarrier
\bibliographystyle{IEEEtran}
\bibliography{references}

\end{document}